\documentclass[%
 reprint,showkeys,
 amsmath,amssymb,
 12pt,
 aps,
 onecolumn
,superscriptaddress
]{revtex4-2}

\usepackage{graphicx}
\usepackage{dcolumn}
\usepackage{bm}
\usepackage{bbold}
\usepackage{physics}
\usepackage{booktabs}
\usepackage{comment}
\usepackage{xcolor}
\usepackage{hyperref}
\usepackage{array, booktabs}

\begin{document}


\title{$SU(3)$ Concurrence for Two-Qutrit System}
\author{Surajit Sen}
\thanks{Corresponding author}
\email{ssen55@yahoo.com}
\thanks{ORCID ID: 0000-0003-3537-2173} 
\author{Tushar Kanti Dey}%
\email{tkdey54@gmail.com}
\thanks{ORCID ID:0000-0003-0610-8912}
\affiliation{%
 Centre of Advanced Studies and Innovation Lab\\
 18 Kali Mohan Road, Tarapur, Silchar 788003, India 
}%




\date{\today}

\vspace{1cm}

\begin{abstract}
We develop a group-theoretic formulation for characterizing
bipartite entanglement in two-qutrit system based on
$SU(3)$ symmetry, extending Wootters' spin-flip formalism
beyond the two-qubit setting. Our construction is founded
on a complete orthonormal set of nine entangled states
in the $SU(3)$ basis and an associated involutory dual
operator. A generalized $X$-state density matrix is
introduced, whose structure induces a decomposition of
the bipartite qutrit Hilbert space into four mutually
orthogonal sectors. This sector-resolved approach enables
the analytical evaluation of its individual concurrence 
contributions and yields 
the total $SU(3)$ concurrence for pure
and a broad class of mixed two-qutrit states. The
formulation recovers the conventional I-concurrence
for the pure $SU(3)$ basis states and provides an
analytically tractable framework for characterizing
the entanglement structure of two-qutrit Yu-Eberly- and 
Werner-like states.
\end{abstract}


\maketitle

\vspace{1cm}

\section{Introduction}
\label{section1} 

Quantum entanglement constitutes one of the most distinctive features of quantum mechanics and plays a central role in quantum computation, quantum communication, and quantum metrology. The ability to characterize and quantify entanglement is therefore of fundamental importance for both theoretical investigations and practical development of quantum technology. For bipartite two-level systems (qubits), an elegant entanglement measure was established by Wootters introducing the concept of concurrence, which provides an analytical measure of entanglement for wide class of mixed two-qubit states \cite{Wootters1997,Wootters1998,Wootters2001}. It is constructed from the spin-flip operator $\sigma_y \otimes \sigma_y$ of two-qubit system and has become a standard tool in the study of quantum correlations, decoherence, and entanglement dynamics \cite{Horodecki2009, Guhne2009, Erhard2020, Friis2019}.
\par 
The rapid development of high-dimensional quantum information processing has motivated considerable interest in studying quantum systems beyond qubits~\cite{Bengtsson2006,Erhard2020,Rafsanjani2012,akhtarshenas2005}. In particular, qutrits, defined in three-dimensional Hilbert space $d=3$, offer several advantages such as, enhanced information processing capacity, increased noise resilience, stronger violations of local realism, and improved security in quantum communication protocols \cite{Bechmann2000,Cerf2002,Collins2002}.  
Several generalizations of concurrence to higher-dimensional systems have been proposed, including the I-concurrence  \textit{et al.}~\cite{Rungta2001}, concurrence vectors for higher-dimensional systems~\cite{Albeverio2001}, concurrence hierarchies~\cite{Fan2003}, and other approaches~\cite{Mintert2004,Chen2012}.
Although these approaches provide important insights into high-dimensional entanglement in qutrit systems, they do not explicitly exploit the intrinsic $SU(3)$ symmetry of bipartite qutrit states. 
\par 
While a qutrit is naturally described within the
framework of the $SU(3)$ group
\cite{Yoo1985,Nath2008,Sen2012}, the geometry of its
generalized Bloch space is considerably more intricate
than that of its qubit counterpart
\cite{Kimura2003,Bertlmann2008,Senbloch2025}.
To characterize the qutrit bipartite entanglement within this
symmetry framework, we recently introduced a class
of $SU(3)$ entangled states in the composite Hilbert
space $\mathcal{H}_A\otimes\mathcal{H}_B$, together
with an inequality that generalizes the conventional
$SU(2)$-based qubit formalism to two-qutrit
systems~\cite{Sen2024}.
These states were subsequently shown to provide a
framework for high-dimensional quantum teleportation
protocols~\cite{Sen2025}, thereby extending Bennett
\textit{et al.}'s original teleportation protocol
to qutrit systems~\cite{Bennett1993}.
\par 
Motivated by the algebraic structure of these $SU(3)$
entangled states ~\cite{Sen2024}, the primary objective of the present work is to develop a sector-resolved framework for
characterizing two-qutrit entanglement. 
More specifically, we construct an $SU(3)$ generalization of the
involutory spin-flip operator, introduce an associated
generalized $X$ structure density matrix, and formulate an
based measure called SU(3) concurrence that explicitly resolves the contribution from individual coherence sectors. We compare the proposed SU(3) concurrence with the conventional I-concurrence~\cite{Rungta2001}, computed from the purity of the reduced state, both for pure states and for some mixed states.
\par 
The remainder of this paper is organized as follows: In Sec.~\ref{section2}, we introduce the nine orthonormal $SU(3)$ entangled states in the two-qutrit computational basis, construct the corresponding $SU(3)$ flip operator, and establish its key algebraic properties. In Sec.~\ref{section3}, we introduce the generalized $X$-state density matrix for two-qutrit system and develop an Wootters-like associated $R$ matrix. Using this generalized $R$ matrix, Sec.~\ref{section4} develops the sector-decomposition method to obtain analytical expression of the $SU(3)$ concurrence for the two-qutrit bipartite system. In Sec.~\ref{section5}, we apply the present formalism to: i) pure SU(3) entangled states, ii) a generalized Yu--Eberly two-qutrit mixed state and then iii) $SU(3)$ Werner state. Finally, in conclusion we summarize the main results and outlines possible applications of the present framework. 

\section{$SU(3)$ Spin-flip operator}
\label{section2}

To develop the spin-flip or self-dual operator within the framework of $SU(3)$ group, we briefly recall the properties of that group. The Gell-Mann matrices expressed in terms of standard basis are, 
\begin{align}
\begin{aligned}
\lambda_1 &= |0\rangle\langle 1| + |1\rangle\langle 0|, \quad 
\lambda_2 = -i(|0\rangle\langle 1| - |1\rangle\langle 0|), \quad 
\lambda_3 = |0\rangle\langle 0| - |1\rangle\langle 1|, \\[2mm]
\lambda_4 &= |0\rangle\langle 2| + |2\rangle\langle 0|, \quad 
\lambda_5 = -i(|0\rangle\langle 2| - |2\rangle\langle 0|), \quad 
\lambda_6 = |1\rangle\langle 2| + |2\rangle\langle 1|, \\[2mm]
\lambda_7 &= -i(|1\rangle\langle 2| - |2\rangle\langle 1|), \quad 
\lambda_8 = \frac{1}{\sqrt{3}}\bigl(|0\rangle\langle 0| + |1\rangle\langle 1| - 2|2\rangle\langle 2|\bigr),
\label{eqn1}
\end{aligned}
\end{align}
which are traceless, Hermitian, and normalized as $\Tr(\lambda_i\lambda_j)=2\delta_{ij}$.\\

The $SU(3)$ counterparts of the standard Bell states consist of 
three diagonal states and six Bell-like off-diagonal exchange states ~\cite{Sen2024}. For the qutrit bipartite system $\vert{}\Phi\rangle \in \mathcal{H}_A \otimes \mathcal{H}_B$, nine orthonormal pure $SU(3)$ entangled basis states are given by
\begin{align}
\begin{aligned}
|\Phi_{00}\rangle &= \frac{1}{\sqrt{3}}\left(|00\rangle+|11\rangle+|22\rangle\right), \\[2mm]
|\Phi_{11}\rangle &= \frac{1}{\sqrt{2}}\left(-|11\rangle+|22\rangle\right), \\[2mm]
|\Phi_{10}^{+}\rangle &= \frac{1}{\sqrt{2}}\left(|10\rangle+|01\rangle\right)\\[2mm]
|\Phi_{10}^{-}\rangle &= \frac{1}{\sqrt{2}}\left(|10\rangle-|01\rangle\right), \\[2mm]
|\Phi_{20}^{+}\rangle &= \frac{1}{\sqrt{2}}\left(|20\rangle+|02\rangle\right), \\[1mm]
|\Phi_{20}^{-}\rangle &= \frac{1}{\sqrt{2}}\left(|20\rangle-|02\rangle\right), \\[2mm]
|\Phi_{21}^{+}\rangle &= \frac{1}{\sqrt{2}}\left(|21\rangle+|12\rangle\right), \\[2mm]
|\Phi_{21}^{-}\rangle &= \frac{1}{\sqrt{2}}\left(|21\rangle-|12\rangle\right), \\[2mm]
|\Phi_{22}\rangle &= \frac{1}{\sqrt{6}}\left(-2|00\rangle+|11\rangle+|22\rangle\right).
\end{aligned}
\label{eqn2}
\end{align}

The natural generalization of the two-qubit spin-flip operator $D_{\mathrm{SU}(2)} = \sigma_y \otimes \sigma_y$~\cite{Wootters1998} to the $\mathrm{SU}(3)$ case is $D_{257} = \sum_{b=2,5,7} \lambda_b \otimes \lambda_b$, constructed from the three antisymmetric Gell-Mann matrices. For the nine orthonormal basis states in Eq.~\eqref{eqn2}, the corresponding concurrence overlaps, defined by $C_{257}(|\psi\rangle) = \bigl|\langle\psi|D_{257}|\psi\rangle\bigr|$, yield $C_{257}(|\Phi_{00}\rangle) = 2$ for the maximally entangled $\mathrm{SU}(3)$ singlet state, $C_{257}(|\Phi_{11}\rangle) = C_{257}(|\Phi_{22}\rangle) = 1$ for the remaining diagonal-subspace states, and $C_{257}(|\Phi_{ij}^{+}\rangle) = C_{257}(|\Phi_{ij}^{-}\rangle) = 1$ ($i > j$) for both the symmetric and antisymmetric off-diagonal states (with eigenvalues $+1$ and $-1$, respectively). This nonuniform value $C_{257}(|\Phi_{00}\rangle) = 2$ relative to the remaining eight basis states stands in sharp contrast to the $\mathrm{SU}(2)$ case, for which all four maximally entangled Bell states yield the universal value $C_{\mathrm{SU}(2)}(|\psi_{\mathrm{Bell}}\rangle) = 1$. This deficiency is inherent in the construction of $D_{257}$, which is not an involutory operator ($D_{257}^2 \neq I_9$). To overcome this limitation, we introduce an involutory $\mathrm{SU}(3)$ dual operator whose eigenbasis consists of the nine aforementioned $\mathrm{SU}(3)$ entangled states.
\par 
To this end, we therefore define the generalized $SU(3)$ flip operator in the computational basis $\big\{\, 
|1\rangle\rangle=|00\rangle,\; |2\rangle\rangle=|01\rangle,\; |3\rangle\rangle=|02\rangle,\; |4\rangle\rangle=|10\rangle,\;  |5\rangle\rangle=|11\rangle,\; |6\rangle\rangle=|12\rangle,\; |7\rangle\rangle=|20\rangle\rangle,\; |8\rangle\rangle=|21\rangle,\; |9\rangle\rangle=|22\rangle\,\big\}$ as 
\begin{align}
D_{SU(3)} = 
{
\begin{pmatrix}
-\frac{1}{3} & 0 & 0 & 0 & \frac{2}{3} & 0 & 0 & 0 & \frac{2}{3} \\
0 & 0 & 0 & 1 & 0 & 0 & 0 & 0 & 0 \\
0 & 0 & 0 & 0 & 0 & 0 & 1 & 0 & 0 \\
0 & 1 & 0 & 0 & 0 & 0 & 0 & 0 & 0 \\
\frac{2}{3} & 0 & 0 & 0 & \frac{2}{3} & 0 & 0 & 0 & -\frac{1}{3} \\
0 & 0 & 0 & 0 & 0 & 0 & 0 & 1 & 0 \\
0 & 0 & 1 & 0 & 0 & 0 & 0 & 0 & 0 \\
0 & 0 & 0 & 0 & 0 & 1 & 0 & 0 & 0 \\
\frac{2}{3} & 0 & 0 & 0 & -\frac{1}{3} & 0 & 0 & 0 & \frac{2}{3}.
\label{eqn3}
\end{pmatrix}
}
\end{align}
\vspace{\fill}
This matrix can also be expressed as a tensor operator of Gell-Mann matrices 
\begin{align}
D_{SU(3)} = \sum_{a,b=0}^{8} c_{ab}\,\lambda_a\otimes\lambda_b, \qquad \lambda_0\equiv I, 
\label{eqn4}
\end{align}
where, $c_{00}=\frac{1}{9},\, c_{03}=c_{30}=-\frac{1}{6},\,
c_{08}=c_{80}=-\frac{1}{6\sqrt{3}}, \,
c_{11}=c_{44}=\frac{5}{6},\,
c_{22}=c_{55}=\frac{1}{6}, \, 
c_{66}=\frac{1}{3}, \,
c_{77}=\frac{2}{3}, \,
c_{33}=\frac{1}{12}, \,
c_{38}=c_{83}=-\frac{1}{4\sqrt{3}}, \,
c_{88}=\frac{1}{4}$ and all other $c_{ab}=0$.
The spectral decomposition of the dual operator in the $SU(3)$ basis is given by  
\begin{align}
\begin{aligned}
D_{SU(3)} = &\phantom{+} |\Phi_{00}\rangle\langle\Phi_{00}| + |\Phi_{11}\rangle\langle\Phi_{11}|- |\Phi_{22}\rangle\langle\Phi_{22}| \\[2mm]
&+ |\Phi_{10}^{+}\rangle\langle\Phi_{10}^{+}|+ |\Phi_{20}^{+}\rangle\langle\Phi_{20}^{+}| +|\Phi_{21}^{+}\rangle\langle\Phi_{21}^{+}|\\[2mm]
&-|\Phi_{10}^{-}\rangle\langle\Phi_{10}^{-}|  
 - |\Phi_{20}^{-}\rangle\langle\Phi_{20}^{-}| -
|\Phi_{21}^{-}\rangle\langle\Phi_{21}^{-}|.
\label{eqn5}
\end{aligned},
\end{align}
The operator $D_{\mathrm{SU}(3)}$ may be regarded as
an algebraic counterpart of the two-qubit spin-flip
operator, whose spectral representation in the Bell
basis is given by
$D_{\mathrm{SU}(2)}=\sigma_y\otimes\sigma_y
\equiv -\ket{\Phi^{+}}\bra{\Phi^{+}}
+\ket{\Phi^{-}}\bra{\Phi^{-}}
+\ket{\Psi^{+}}\bra{\Psi^{+}}
-\ket{\Psi^{-}}\bra{\Psi^{-}}$, both being Hermitian
and involutory operators with eigenvalues $\pm1$.
Similar to $D_{SU(2)}$, this symmetric, real and dual matrix has following properties  
\begin{align}
\begin{aligned}
D_{SU(3)}^2 =& I_9,\quad D_{SU(3)}^\dagger = D_{SU(3)},\quad D_{SU(3)}^{-1} D_{SU(3)}=I_9. \\[2mm]
&\operatorname{Tr}(D_{SU(3)}) = 1, \quad 
\det(D_{SU(3)}) = 1,  
\label{eqn6}
\end{aligned}
\end{align}
and the operation of the spin-flip operator on various $SU(3)$ entangled states gives 
\begin{align}
\begin{aligned}
&D_{SU(3)}|\Phi_{00}\rangle = +|\Phi_{00}\rangle,\quad
D_{SU(3)}|\Phi_{10}^{+}\rangle = +|\Phi_{10}^{+}\rangle,\quad
D_{SU(3)}|\Phi_{10}^{-}\rangle = -|\Phi_{10}^{-}\rangle,\\[2mm]
&D_{SU(3)}|\Phi_{20}^{+}\rangle = +|\Phi_{20}^{+}\rangle,\quad
D_{SU(3)}|\Phi_{11}\rangle =+|\Phi_{11}\rangle,\quad
D_{SU(3)}|\Phi_{20}^{-}\rangle = -|\Phi_{20}^{-}\rangle,\\[2mm]
&
D_{SU(3)}|\Phi_{21}^{+}\rangle = +|\Phi_{21}^{+}\rangle,\quad 
D_{SU(3)}|\Phi_{21}^{-}\rangle = -|\Phi_{21}^{-}\rangle,\quad
D_{SU(3)}|\Phi_{22}\rangle = -|\Phi_{22}\rangle.
\label{eqn7}
\end{aligned}
\end{align}
Since all states are real in the computational basis, $|\psi\rangle=|\psi^*\rangle \in \mathbb{R}$, then using Eq.~\eqref{eqn7}, we have the following expectation values
\begin{align}
\langle \psi | D_{\text{SU(3)}} | \psi^* \rangle = \begin{cases} 
1 & \text{for } |\psi_i\rangle \in \{\ket{\Phi_{00}}, \ket{\Phi_{11}}, \ket{\Phi_{10}^{+}}, \ket{\Phi_{20}^{+}}, \ket{\Phi_{21}^{+}}\},\\[2mm]
-1 & \text{for } |\psi_i\rangle \in \{\ket{\Phi_{22}}, \ket{\Phi_{10}^{-}}. \ket{\Phi_{20}^{-}}, \ket{\Phi_{21}^{-}}\}. 
\end{cases}
\label{eqn8}
\end{align}
and for each $SU(3)$ entangled state the dual-overlap functional gives   
\begin{align}
C_{\mathrm{SU}(3)}^{\mathrm{flip}}(\Phi_\alpha)
\equiv \left|\langle\Phi_\alpha|D_{\mathrm{SU}(3)}|\Phi_\alpha^*\rangle \right|=1,
\label{eqn9}
\end{align}
which is similar to $\left|\langle\Psi_{\mathrm{Bell}}|D_{\mathrm{SU}(2)}|\Psi_{\mathrm{Bell}}^*\rangle\right|=1$ obtained using the Bell states. However, owing to the higher-dimensional structure of $SU(3)$ group and the resulting richer Schmidt structure
of bipartite three-level systems, the saturation of the dual-overlap functional does not necessarily
imply maximal entanglement. Although the proposed involutory $SU(3)$ dual operator
provides a natural algebraic framework for organizing the nine entangled basis states, the resulting unit overlap does not reproduce the conventional I-concurrence for two-qutrit systems ($d=3$)
\cite{Rungta2001}, which yields \cite{Rungta2001},
\begin{align}
C_I(\ket{\Phi})=
\begin{cases}
\displaystyle\frac{2}{\sqrt{3}},
&\ket{\Phi}=\ket{\Phi_{00}},\\[2mm]
1,
&\ket{\Phi}=\ket{\Phi_{11}},\ket{\Phi_{22}},
\ket{\Phi_{10}^{\pm}},\ket{\Phi_{20}^{\pm}},
\ket{\Phi_{21}^{\pm}}.
\end{cases}
\label{eqn10}
\end{align}
This necessitates an alternative formulation of the entanglement measure based on the $SU(3)$ dual operator that properly accounts for the contributions arising from the higher-dimensional structure of qutrit systems.

\section{Generalized Wootters $\mathbf{R}$ matrix}
\label{section3}

In this section, we focus on the construction of the generalized $X$-state density matrix for a bipartite qutrit system. For two-qubit case, which is based on the $SU(2)$ symmetry group, the Bell--CHSH correlation operator is given by $\hat{C}_{2\otimes2}=-\sqrt{2}\left(\sigma_3\otimes\sigma_3+\sigma_1\otimes\sigma_1\right)$. In the Bell basis, this matrix displays a distinct $X$-shaped structure with the maximal Tsirelson bound of $2\sqrt{2}$~\cite{NielsenChuang2000,Sen2024}. 
The $X$-state density matrix can be decomposed into two mutually orthogonal $2\times2$ subspaces, allowing the concurrence of each subspace may be computed independently. This observation serves as the guiding principle for constructing the generalized $X$-state density matrix from the $SU(3)$-symmetric correlation function $\hat{C}_{3\otimes3}$ introduced in Ref.~\cite{Sen2024}. 
Thus the generalized $X$ state density matrix in the computational basis of order $\big\{\,|1\rangle\rangle,\; |2\rangle\rangle,\; \dots\,|9\rangle\rangle\big\}$ is given by
\begin{align}
\rho_X=
{
\begin{pmatrix}
\rho_{11} & 0 & 0 & 0 & \rho_{15} & 0 & 0 & 0 & \rho_{19} \\
0 & \rho_{22} & 0 & \rho_{24} & 0 & 0 & 0 & 0 & 0 \\
0 & 0 & \rho_{33} & 0 & 0 & 0 & \rho_{37} & 0 & 0 \\
0 & \rho_{42} & 0 & \rho_{44} & 0 & 0 & 0 & 0 & 0 \\
\rho_{51} & 0 & 0 & 0 & \rho_{55} & 0 & 0 & 0 & \rho_{59} \\
0 & 0 & 0 & 0 & 0 & \rho_{66} & 0 & \rho_{68} & 0 \\
0 & 0 & \rho_{73} & 0 & 0 & 0 & \rho_{77} & 0 & 0 \\
0 & 0 & 0 & 0 & 0 & \rho_{86} & 0 & \rho_{88} & 0 \\
\rho_{91} & 0 & 0 & 0 & \rho_{95} & 0 & 0 & 0 & \rho_{99}
\end{pmatrix}
}.
\label{eqn11}
\end{align}
Using the dual operator $D_{SU(3)}$ introduced in Eq.~\eqref{eqn3}, we define the generalized spin-flipped density matrix as
$\widetilde{\rho}_X = D_{SU(3)}\rho_X^{*}D_{SU(3)}$,
where the asterisk denotes complex conjugation of the density matrix. The corresponding $R$ matrix, 
$\mathbf{R}_{(3)} = \rho_X\widetilde{\rho}_X$,
which constitutes a two-qutrit generalization of the product matrix used in Wootters' formalism for two-qubit systems, takes the form
\begin{align}
\mathbf{R}_{\text{SU(3)}}=
{\small\begin{pmatrix}
R_{11} & 0 & 0 & 0 & R_{51} & 0 & 0 & 0 & R_{91} \\
0 & R_{22} & 0 & R_{42} & 0 & 0 & 0 & 0 & 0 \\
0 & 0 & R_{33} & 0 & 0 & 0 & R_{73} & 0 & 0 \\
0 & R_{24} & 0 & R_{44} & 0 & 0 & 0 & 0 & 0 \\
R_{15} & 0 & 0 & 0 & R_{55} & 0 & 0 & 0 & R_{95} \\
0 & 0 & 0 & 0 & 0 & R_{66} & 0 & R_{86} & 0 \\
0 & 0 & R_{37} & 0 & 0 & 0 & R_{77} & 0 & 0 \\
0 & 0 & 0 & 0 & 0 & R_{68} & 0 & R_{88} & 0 \\
R_{19} & 0 & 0 & 0 & R_{59} & 0 & 0 & 0 & R_{99}
\label{eqn12}
\end{pmatrix}}.
\end{align}
Now the key observation is that this matrix can de written in block diagonal form with four distinct blocks, i.e., 
\begin{align}
\mathbf{R}_{\text{SU(3)}} =\mathbf{R}_{(2,4)} \oplus \mathbf{R}_{(3,7)}\oplus  \mathbf{R}_{(6,8)}\oplus\mathbf{R}_{(1,5,9)},
\label{eqn13}
\end{align}
where the $2\times 2$ blocks are,
\begin{subequations}
\begin{align}
    \mathbf{R}_{(2,4)} &= \begin{pmatrix}
R_{22} & R_{24} \\
R_{42} & R_{44}
\end{pmatrix}=\begin{pmatrix} \rho_{22}\rho_{44} + \rho_{24}\rho_{42} & \rho_{22}\rho_{24} + \rho_{24}\rho_{22} \\[.2cm] \rho_{42}\rho_{44} + \rho_{44}\rho_{42} & \rho_{42}\rho_{24} + \rho_{44}\rho_{22} \end{pmatrix}, 
\end{align}
\begin{align}
    \mathbf{R}_{(3,7)} &=\begin{pmatrix}
R_{33} & R_{73} \\
R_{37} & R_{77}
\end{pmatrix}= \begin{pmatrix} \rho_{33}\rho_{77} + \rho_{37}\rho_{73} & \rho_{33}\rho_{37} + \rho_{37}\rho_{33} \\[.2cm] \rho_{73}\rho_{77} + \rho_{77}\rho_{73} & \rho_{73}\rho_{37} + \rho_{77}\rho_{33} \end{pmatrix}, \\[.4cm]
    \mathbf{R}_{(6,8)} &=\begin{pmatrix}
R_{66} & R_{86} \\
R_{68} & R_{88}
\end{pmatrix}= \begin{pmatrix} \rho_{66}\rho_{88} + \rho_{68}\rho_{86} & \rho_{66}\rho_{68} + \rho_{68}\rho_{66} \\[.2cm] \rho_{86}\rho_{88} + \rho_{88}\rho_{86} & \rho_{86}\rho_{68} + \rho_{88}\rho_{66} \end{pmatrix}.
\end{align}
\label{eqn14}
\end{subequations}
Remaining $3\times 3$ matrix of the ($1,5,9$) sector is given by 
\begin{subequations}
\begin{align}
    \mathbf{R}_{(1,5,9)}=\begin{pmatrix}
\mathcal{R}_{11} & \mathcal{R}_{15} & \mathcal{R}_{19} \\
\mathcal{R}_{51} & \mathcal{R}_{55} & \mathcal{R}_{59} \\
\mathcal{R}_{91} & \mathcal{R}_{95} & \mathcal{R}_{99}
\end{pmatrix}=A_{159} \cdot \widetilde{A}_{159},
\label{eqn12a}
\end{align}
with the self-dual matrix given by $\widetilde{A}_{159} =M A_{159}^* M$ with 
\begin{align}
   A_{159} = \begin{pmatrix}
\rho_{11} & \rho_{15} & \rho_{19} \\
\rho_{51} & \rho_{55} & \rho_{59} \\
\rho_{91} & \rho_{95} & \rho_{99}
\end{pmatrix}, \qquad M = \frac{1}{3}
\begin{pmatrix}
-1 & 2 & 2 \\
2 & 2 & -1 \\
2 & -1 & 2
\end{pmatrix}, \qquad M^2 = I_3. 
\label{eqn12b}
\end{align} 
\label{eqn15}
\end{subequations}
These four independent subspaces, ($2,4$), ($3,7$), ($6,8$) and ($1,5,9$) of the $\mathbf{R}$-matrix play a central role to derive the analytical expression of SU(3) concurrence of bipartite two-qutrit system. 

\section{Sector Decomposition of $SU(3)$ Concurrence}
\label{section4}

Having constructed the generalized spin-flipped density R-matrix $\widetilde{\rho}_X$ and the corresponding Wootters matrix $R_{\mathrm{SU}(3)}=\rho_X\widetilde{\rho}_X$, we now proceed to evaluate the concurrence of a two-qutrit system for each of these sector. Exploiting the Hermiticity of the density matrix, namely $\rho_{ii}\in\mathbb{R}$ and $\rho_{ij}=\rho_{ji}^{*}$, the eigenvalue spectra is given by 
\begin{align}
\begin{aligned}
\Lambda_{(2,4)}^{\pm} &=\left(\sqrt{\rho_{22}\rho_{44}}
\pm |\rho_{24}|\right)^2, \\[2mm]
\Lambda_{(3,7)}^{\pm} &= \left(
\sqrt{\rho_{33}\rho_{77}}\pm
|\rho_{37}|\right)^2,\\[2mm]
\Lambda_{(6,8)}^{\pm}&=\left(\sqrt{\rho_{66}\rho_{88}}\pm
|\rho_{68}|
\right)^2.
\label{eqn16}
\end{aligned}
\end{align}
Arranging the eigen values in non-increasing order, the concurrences of three two-dimensional sectors follow from Wootters' prescription 
\begin{subequations}
\begin{align}
C_{24}
&=\max\left\{0,\sqrt{\Lambda_{(24)}^{+}}
-\sqrt{\Lambda_{(24)}^{-}}\right\}
=2|\rho_{24}|,\\[2mm]
C_{37}
&=\max\left\{0,\sqrt{\Lambda_{(37)}^{+}}
-\sqrt{\Lambda_{(37)}^{-}}\right\}
=2|\rho_{37}|,\\[2mm]
C_{68}
&=\max\left\{0,\sqrt{\Lambda_{(68)}^{+}}
-\sqrt{\Lambda_{(68)}^{-}}\right\}
=2|\rho_{68}|.
\end{align}
\label{eqn17}
\end{subequations}
while, the three dimensional $(1,5,9)$ sector, we introduce a generalized I-concurrence, namely,  
\begin{align}
C_{159}^{(I)}
=\sqrt{2\left[
\operatorname{Tr}(A_{159}^{2})
-\operatorname{Tr}(A_{159,\mathrm{diag}}^{2})
\right]}.
\label{eqn18}
\end{align}
It is worth noting that taking $\operatorname{Tr}(A_{159}^2)=1$ and 
$\operatorname{Tr}(\rho_A^2)
=\operatorname{Tr}(A_{159,\mathrm{diag}}^2)$, Eq.\eqref{eqn18} gives conventional definition of I-concurrence \cite{Rungta2001} 
\begin{align}
C_I(|\psi\rangle)
=\sqrt{2\left[1-\operatorname{Tr}(\rho_A^2)\right]}.
\label{eqn19}
\end{align}
Since the four sectors are mutually orthogonal, so their sector contributions can be assembled in the form a concurrence vector \cite{Li2008,Chen2012}
\begin{align}
\boldsymbol{\mathcal C}_{\mathrm{SU}(3)}
=
\begin{pmatrix}
C_{24}\\
C_{37}\\
C_{68}\\
C_{159}^{(I)}
\end{pmatrix},
\label{eqn20}
\end{align}
and total $SU(3)$ concurrence quadrature (or simply $SU(3)$ concurrence) is defined as the Euclidean norm of the sector-resolved concurrence vector
\begin{align}
\begin{aligned}
C_{\mathrm{SU}(3)}
&=\left\|\boldsymbol{\mathcal C}_{\mathrm{SU}(3)}\right\|\\[2mm]
&=\sqrt{
C_{24}^2+C_{37}^2+C_{68}^2+
\left(C_{159}^{(I)}\right)^2}.
\end{aligned}
\label{eqn21}
\end{align}
Substituting Eqs.~(\ref{eqn17}) and (\ref{eqn18}) into Eq.\eqref{eqn21} yields the desired total SU(3) concurrence of the system 
\begin{align}
    C_{\mathrm{SU}(3)}
=\Big[4\left(|\rho_{24}|^2+|\rho_{37}|^2+|\rho_{68}|^2\right)+
2\left[
\operatorname{Tr}(A_{159}^{2})
-\operatorname{Tr}(A_{159,\mathrm{diag}}^{2})
\right]\Big]^{1/2}.
\label{eqn22}
\end{align}
We now show how the SU(3) concurrence measure provides a unified framework to characterize the two-qutrit pure and a wide class of mixed states.

\section{Applications}
\label{section5} 

\subsection{Pure SU(3) entangled states}
\label{section5a} 

Having established the sector-resolved formulation of the $SU(3)$ concurrence, we now compare its consistency with conventional entanglement measures for the nine orthonormal two-qutrit pure states introduced in Eq.\eqref{eqn2}. For a subsystem with a reduced density matrix $\rho_A=\operatorname{Tr}_B(\rho)$, we consider following properties to characterize the entanglement: Schmidt rank $r=\operatorname{rank}(\rho_A)$, the reduced-state purity $\operatorname{Tr}(\rho_A^2)$,  conventional I-concurrence  
$C_I=\sqrt{2[1-\operatorname{Tr}(\rho_A^2)]}$ \textit{et al.}~\cite{Rungta2001} and 
the negativity $\mathcal{N}=(\|\rho^{T_B}\|_1-1)/2$. These measures, together with the SU(3) concurrence $C_{\mathrm{SU}(3)}^{pure}$ obtained from Eq.~\eqref{eqn22}, are summarized in Table~\ref{table1}. The agreement between the SU(3) concurrence ($4$-column) and the I-concurrence ($5$-column) establishes 
the consistency of the proposed sector-resolved construction for the pure two-qutrit states. More specifically, for all pure states the SU(3) concurrence $C_I(\ket{\Phi})$ evaluated from Eq.~\eqref{eqn22} is given by 
\begin{subequations}
\begin{align}
C_{\mathrm{SU}(3)}^{pure}=
\begin{cases}
\displaystyle\frac{2}{\sqrt{3}},
&\ket{\Phi}=\ket{\Phi_{00}},\\[3mm] 
1,
&\ket{\Phi}=\ket{\Phi_{11}},\ket{\Phi_{22}}, 
\ket{\Phi_{10}^{\pm}},\ket{\Phi_{20}^{\pm}},
\ket{\Phi_{21}^{\pm}}, 
\end{cases}
\end{align}
which also ensures the separability of computational states
\begin{align}
C_{\mathrm{SU}(3)}^{pure}(|ij\rangle)=0,
\qquad
\forall\,i,j\in\{0,1,2\}. 
\end{align}
\label{eqn23}
\end{subequations}
\begin{table}[t]
\caption{\label{table1}
Comparison of the $SU(3)$ concurrence $C_{\mathrm{SU}(3)}^{\rm pure}$ 
with the I-concurrence $C_I^{\rm pure}$ and related measures for the nine pure states: 
the Schmidt rank $r$, reduced purity $\operatorname{Tr}(\rho_A^2)$
and the negativity $\mathcal{N}$.}
\begin{ruledtabular}
\begin{tabular}{lccccc}
State & $r$ & $\operatorname{Tr}(\rho_A^2)$ & $C_{\mathrm{SU}(3)}^{pure}$ & $C_I^{pure}$ & $\mathcal{N}$ \\
\hline
\(\ket{\Phi_{00}}\) & 3 & \(1/3\) & \(2/\sqrt{3}\) & \(2/\sqrt{3}\) & 1 \\
\(\ket{\Phi_{22}}\) & 3 & \(1/2\) & 1 & 1 & \(5/6\) \\
\(\ket{\Phi_{11}},\ \ket{\Phi_{ij}^{\pm}}\) & 2 & \(1/2\) & 1 & 1 & \(1/2\) \\
\end{tabular}
\end{ruledtabular}
\end{table}
This result is precisely in agreement with the conventional scalar I-concurrence obtained in Eq.\eqref{eqn10} for all pure states snd we have 
\begin{align}
C^{pure}_{I}=C_{\mathrm{SU}(3)}^{pure},
\qquad 
\forall \quad \ket{\Phi_\alpha}. 
\label{eqn24}
\end{align}
Eq.~\eqref{eqn20} may be regarded as a stringent criterion for identifying orthonormal pure SU(3) entangled states in higher dimension apart from dual-overlap based relation Eq~\eqref{eqn9}. 
We next consider some physically relevant examples of mixed states using the proposed sector-resolved framework developed here.
\subsection{$SU(3)$ Yu-Eberly state}
\label{section5b} 

Yu--Eberly formulation of Wootters' concurrence for two-qubit system has found widespread applications in the study of quantum entanglement and coherence phenomena. Owing to its closed analytical form, it has been extensively used to investigate entanglement sudden death (ESD) \cite{YuEberly2007,YuEberly2009}, decoherence \cite{YuEberly2007}, cavity dynamics \cite{Yonac2006} and formulating various characteristics of mixed states \cite{Rau2009,Ali2010}. 
We now extend this idea to develop the generalized $SU(3)$ Yu--Eberly state, which can be read off directly from the density matrix in Eq.~\eqref{eqn11}
\begin{align}
\rho_{\mathrm{YE}}^{\mathrm{SU(3)}}=
\begin{pmatrix}
a & 0 & 0 & 0 & w & 0 & 0 & 0 & y \\
0 & p & 0 & z & 0 & 0 & 0 & 0 & 0 \\
0 & 0 & u & 0 & 0 & 0 & s & 0 & 0 \\
0 & z^{*} & 0 & p & 0 & 0 & 0 & 0 & 0 \\
w^{*} & 0 & 0 & 0 & b & 0 & 0 & 0 & x \\
0 & 0 & 0 & 0 & 0 & m & 0 & t & 0 \\
0 & 0 & s^{*} & 0 & 0 & 0 & u & 0 & 0 \\
0 & 0 & 0 & 0 & 0 & t^{*} & 0 & m & 0 \\
y^{*} & 0 & 0 & 0 & x^{*} & 0 & 0 & 0 & c
\end{pmatrix},
\label{eqn25}
\end{align}
where $a,b,c,p,u,m\in\mathbb{R}$ denote the population probabilities with $w,x,y,z,s,t\in\mathbb{C}$ represent the quantum coherences. The density matrix satisfies the normalization condition
\begin{align}
\mathrm{Tr}(\rho_{\mathrm{YE}}^{\mathrm{SU(3)}})
=a+b+c+2(p+u+m)=1.
\label{eqn26}
\end{align}
The density matrix corresponds to three $2\times2$ Hermitian blocks 
\begin{subequations}
\begin{align}
\mathbf{R}_{(2,4)}
&=
\begin{pmatrix}
p^2+|z|^2 & 2pz^* \\
2pz & p^2+|z|^2
\end{pmatrix},\\[2mm] 
\mathbf{R}_{(3,7)}&=
\begin{pmatrix}
u^2+|s|^2 & 2us^* \\
2us & u^2+|s|^2
\end{pmatrix},\\[2mm]
\mathbf{R}_{(6,8)}&=
\begin{pmatrix}
m^2+|t|^2 & 2mt^* \\
2mt & m^2+|t|^2
\end{pmatrix}.
\end{align}
\label{eqn27}
\end{subequations}
which can be readily diagonalized to give the following concurrences following Wootters' prescription 
\begin{subequations}
\begin{align}
    C_{24} &= \sqrt{\Lambda^{+}_{24}} - \sqrt{\Lambda^{-}_{24}}
= \bigl(p + |z| - \bigl| p - |z| \bigr|\bigl) = 2|z|,\\[2mm]
    C_{37} &= \sqrt{\Lambda^{+}_{37}} - \sqrt{\Lambda^{-}_{37}}
= \bigl(u + |s| - \bigl| u - |s| \bigr|\bigl) = 2|s|,\\[2mm]
    C_{68} &= \sqrt{\Lambda^{+}_{68}} - \sqrt{\Lambda^{-}_{68}}
= \bigl(t + |m| - \bigl| t - |m| \bigr|\bigl) = 2 |m|,
\end{align}
\label{eqn28}
\end{subequations}
while the three-dimensional ($1,5,9$) sector is 
\begin{align}
A_{YE}=A_{159} = \begin{pmatrix}
a & w & y \\
w^* & b & x \\
y^* & x^* & c
\end{pmatrix},
\label{eqn29}
\end{align}
Noting that the corresponding spectral purities are given by
\begin{subequations}
\label{eqn27}
\begin{align}
\operatorname{Tr}(A_{\mathrm{YE}}^2)
&=a^2+b^2+c^2
+2\left(|w|^2+|x|^2+|y|^2\right),\\[2mm]
\operatorname{Tr}(A_{\mathrm{YE,diag}}^2)
&=a^2+b^2+c^2,
\label{eqn30}
\end{align}
\end{subequations}
we obtain from Eq.~\eqref{eqn18} the concurrence
contribution of this $3\times 3$ sector as
\begin{align}
\begin{aligned}
C_{159}^{\mathrm{YE}}
&=\sqrt{2\left[
\operatorname{Tr}(A_{\mathrm{YE}}^2)
-\operatorname{Tr}(A_{\mathrm{YE,diag}}^2)
\right]}
\\[2mm]
&=2\sqrt{|w|^2+|y|^2+|x|^2}.
\label{eqn31}
\end{aligned}
\end{align}
Substituting Eqs.~\eqref{eqn28} and \eqref{eqn31}
into Eq.~\eqref{eqn21}, we obtain the $SU(3)$
I-concurrence quadrature for the generalized
Yu--Eberly state,
\begin{equation}
C_{\mathrm{SU}(3)}^{\mathrm{YE}}
=2\,\Big[
|z|^2+|s|^2+|t|^2
+|w|^2+|y|^2+|x|^2
\Big]^{1/2},
\label{eqn32}
\end{equation}
which provides an analytically tractable expression
for investigating the coherence dynamics of a broad
class of mixed two-qutrit systems.
To compare this result with the conventional the I-concurrence we calculates it  
from Eq.\eqref{eqn19} using reduced-purity of the SU(3) Yu-Eberly matrix 
\begin{align}
C_{I}^{\mathrm{YE}}
=\Big[2\big\{1
&-(a+p+u)^2-(b+p+m)^2-(c+u+m)^2\big\}\Big]^{1/2},
\label{eqn33}
\end{align}
which, contrast to the pure SU(3) entangled states shown in Eq.~\eqref{eqn24}. A comparison of Eqs.~\eqref{eqn32} and \eqref{eqn33} reveals a fundamental distinction between the proposed sector-resolved $SU(3)$ concurrence and the direct reduced-purity expression of the conventional I-concurrence. Whereas the former depends explicitly on the six independent off-diagonal coherences of the generalized Yu--Eberly density matrix, the latter is determined exclusively by the reduced-state populations. 
The coherence-dependent structure of $C_{\mathrm{SU}(3)}^{\mathrm{YE}}$ is particularly important to study the decohence and open-system dynamics.

\subsection{$SU(3)$ Werner states}
\label{section5c} 

A generalized family of $\mathrm{SU}(3)$ Werner-like states constructed from the nine orthonormal $\mathrm{SU}(3)$ entangled basis states in the two-qutrit Hilbert space is given by~\cite{Rungta2003}
\begin{align}
\rho_W^{(\alpha)}(p)
=p\,|\Phi_{\alpha}\rangle\langle\Phi_{\alpha}|
+\frac{1-p}{9}I_{9},
\qquad
p\in[0,1],
\label{eqn34}
\end{align}
where $\alpha\in\{00,11,22,10^{\pm},20^{\pm},21^{\pm}\}$ labels the $\mathrm{SU}(3)$ entangled basis states, and the mixing parameter $p$ continuously interpolates between the maximally mixed state ($p=0$) and the corresponding pure entangled state ($p=1$). 
 
For $\alpha=00$, the isotropic Werner state $\rho_W^{(\Phi_{00})}$, three identical $2\times2$ sector matrices follow from Eq.~\eqref{eqn14} are  
\begin{align}
\mathbf{R}_{(2,4)}^{(\Phi_{00})}=
\mathbf{R}_{(3,7)}^{(\Phi_{00})}=
\mathbf{R}_{(6,8)}^{(\Phi_{00})}=
\frac{(1-p)^2}{81}
\begin{pmatrix}
1&0\\
0&1
\end{pmatrix}. 
\label{eqn35}
\end{align}
which corresponding eigenvalues 
\begin{align}
\mu_{24}^{\pm}=\frac{(1-p)^2}{81},\quad 
\mu_{37}^{\pm}=\frac{(1-p)^2}{81},\quad 
\mu_{68}^{\pm}=\frac{(1-p)^2}{81}, 
\label{eqn36}
\end{align}
gives the concurrences  
\begin{align}
C_{W,24}^{(\Phi_{00})}=C_{W,37}^{(\Phi_{00})}=C_{W,68}^{(\Phi_{00})}=0.
\label{eqn37}
\end{align}
From Eq.~\eqref{eqn18}, the concurrence contribution
of the three-dimensional $(1,5,9)$ sector of the
Werner-like state associated with $\ket{\Phi_{00}}$
is given by
\begin{align}
C_{159}^{(\Phi_{00}),\mathrm{W}}
&=\sqrt{2\left\{
\operatorname{Tr}\left[
\left(A_W^{(\Phi_{00})}\right)^2
\right]
-\operatorname{Tr}\left[
\left(A_{W,\mathrm{diag}}^{(\Phi_{00})}\right)^2
\right]
\right\}},
\label{eqn38}
\end{align}
where the sector matrix and its diagonal counterpart
are given by
\begin{subequations}\label{eqn39}
\begin{align}
A_W^{(\Phi_{00})}
&=\frac{1}{9}
\begin{pmatrix}
1+2p & 3p & 3p\\
3p & 1+2p & 3p\\
3p & 3p & 1+2p
\end{pmatrix},\\[2mm]
A_{W,\mathrm{diag}}^{(\Phi_{00})}
&=\frac{1+2p}{9}I_3,
\end{align}
with the corresponding spectral purities
\begin{align}
\operatorname{Tr}\left[
\left(A_W^{(\Phi_{00})}\right)^2
\right]
&=\frac{1+4p+22p^2}{27},\\[2mm]
\operatorname{Tr}\left[
\left(A_{W,\mathrm{diag}}^{(\Phi_{00})}\right)^2
\right]
&=\frac{1+4p+4p^2}{27}.
\end{align}
\end{subequations}
Plugging them in Eq.~\eqref{eqn38}
yields the concurrence contribution of the
three-dimensional sector,
\begin{align}
C_{159}^{(\Phi_{00}),\mathrm{W}}(p)
=\frac{2p}{\sqrt{3}}.
\label{eqn40}
\end{align}
Combining the sector-specific contributions given
by Eqs.~\eqref{eqn37} and \eqref{eqn40} through
Eq.~\eqref{eqn21}, we obtain the total sector-resolved
$SU(3)$ concurrence for the Werner-like state
associated with $\ket{\Phi_{00}}$,
\begin{align}
C_{\mathrm{SU}(3)}^{(\Phi_{00}),\mathrm{W}}(p)
=\frac{2p}{\sqrt{3}}.
\label{eqn41}
\end{align}
Proceeding similar way we can calculate the SU(3) concurrence of the isotropic and all non-isotropic states in compact form 
\begin{align}
C_{SU(3)}^{W}(p)=
\begin{cases}
\dfrac{2p}{\sqrt{3}}, & \qquad |\Phi_{00}\rangle,\\[3mm]
p, & \text{remaining eight states},
\end{cases}
\label{eqn42}
\end{align}
which is markedly different from that I-concurrence obtained Eq.\eqref{eqn19} 
\begin{align}
C_{I}^{\mathrm{W}}(p)=
\begin{cases}
\dfrac{2}{\sqrt{3}}, & \qquad |\Phi_{00}\rangle,\\[3mm]
\sqrt{\dfrac{4-p^{2}}{3}}, & \text{remaining eight states}, 
\end{cases}
\label{eqn43}
\end{align}
shown in Table~\eqref{table2}. Combining both branches of Eqs.~\eqref{eqn42} and \eqref{eqn43} yield a single unified relation valid for all nine $\mathrm{SU}(3)$ Werner states across $p \in [0,1]$ 
\begin{align}
\left(C_I^{\mathrm W}\right)^2
=
\left(C_{\mathrm{SU}(3)}^{\mathrm W}\right)^2
+\frac{4}{3}(1-p^2),
\label{eqn41}
\end{align}
where the additional term arises from the mixedness of the Werner states makes it different from the pure state in the orthonormal $\mathrm{SU}(3)$ entangled basis state. 
%
%
\begin{table}[t]
\caption{\label{table2}
Comparison of the sector-resolved $SU(3)$ concurrence $C_{\mathrm{SU}(3)}^{\rm W}$
with the I-concurrence $C_I^{\mathrm{W}}$ for the generalized Werner-like states
$\rho_W^{(\alpha)}(p)=p|\Phi_\alpha\rangle\langle\Phi_\alpha|+(1-p)I_9/9$.
Here $f(p)=\sqrt{(4-p^2)/3}$.}
\begin{ruledtabular}
\begin{tabular}{lcccccc}
State & $C_{24}$ & $C_{37}$ & $C_{68}$ & $C_{159}$ & $C_{\mathrm{SU}(3)}$ & $C_I$ \\
\hline
$\rho_W^{(\Phi_{00})}$ & 0 & 0 & 0 & $2p/\sqrt{3}$ & $2p/\sqrt{3}$ & $2/\sqrt{3}$ \\
$\rho_W^{(\Phi_{11})}$, $\rho_W^{(\Phi_{22})}$ & 0 & 0 & 0 & $p$ & $p$ & $f(p)$ \\
$\rho_W^{(\Phi_{10}^{\pm})}$ & $p$ & 0 & 0 & 0 & $p$ & $f(p)$ \\
$\rho_W^{(\Phi_{20}^{\pm})}$ & 0 & $p$ & 0 & 0 & $p$ & $f(p)$ \\
$\rho_W^{(\Phi_{21}^{\pm})}$ & 0 & 0 & $p$ & 0 & $p$ & $f(p)$ \\
\end{tabular}
\end{ruledtabular}
\end{table}
\begin{figure}[t]
    \centering
    \includegraphics[width=0.7\columnwidth]
    {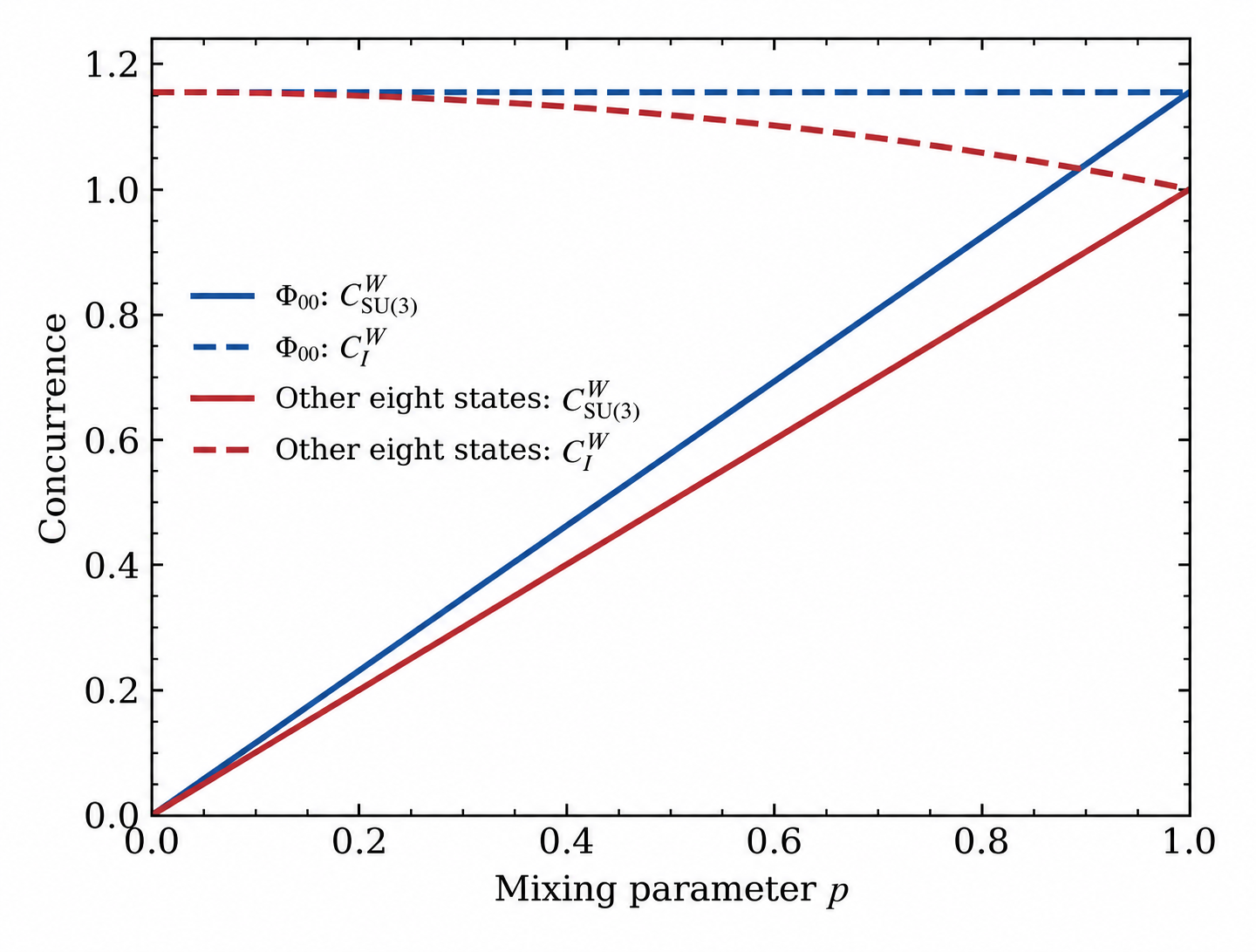}
    \caption{
    Comparison of the $SU(3)$ concurrence
    $C_{\mathrm{SU}(3)}^{\rm W}(p)$
    (solid curves) with the I-concurrence $C_I^{\rm W}$ (dashed curves) as a function of the mixing parameter $p$
    for the nine generalized Werner-like states
    $\rho_W^{(\alpha)}(p)
    =p\ket{\Phi_\alpha}\bra{\Phi_\alpha}
    +(1-p)I_9/9$.
    The blue curves correspond to $\ket{\Phi_{00}}$,
    whereas the red curves correspond to the
    remaining eight entangled basis states.
    Both prescriptions coincide in the pure-state
    limit $p=1$, while for SU(3) concurrence it 
    vanishes in the maximally mixed limit, $p=0$.
    }
    \label{figure1}
\end{figure}
The behavior of the proposed $SU(3)$ concurrence for the nine generalized Werner-like states is compared with the reduced-purity based conventional I-concurrence in Fig.~\ref{figure1}. For the state $\ket{\Phi_{00}}$, the direct evaluation of 
Eq.~\eqref{eqn43} yields $C_{I}^{\rm W}=2/\sqrt{3}$, i.e., 
independent of the mixing parameter $p$, whereas the SU(3) concurrence increases linearly as
$C_{\mathrm{SU}(3)}^{\rm W}(p)=2p/\sqrt{3}$. For the remaining eight Werner-like states,
namely, $\ket{\Phi_{11}}$, $\ket{\Phi_{22}}$, $\ket{\Phi_{10}^{\pm}}$,
$\ket{\Phi_{20}^{\pm}}$, and $\ket{\Phi_{21}^{\pm}}$,
it decreases monotonically as $C_{I}^{\rm W}(p)=\sqrt{(4-p^2)/3}$, 
contrast to proposed one which increases linearly
as $C_{\mathrm{SU}(3)}^{\rm W}(p)=p$.
Although both prescriptions reproduce identical
concurrence values in the pure-state limit $p=1$,
their behavior differs substantially in the
maximally mixed limit $p=0$, where the SU(3) concurrence vanishes while the direct reduced-purity
expression attains its maximal value $2/\sqrt{3}$.
The sector-resolved formulation is sensitive to the progressive degradation of coherence under white-noise admixture, whereas the direct reduced-purity expression either remains constant or increases with increasing mixedness.

\section{Conclusion}
\label{section6}

In this paper, we have developed a sector-resolved formalism for characterizing the entanglement of two-qutrit system by exploiting their underlying $\mathrm{SU}(3)$ symmetry. Our construction is founded on a set of nine $\mathrm{SU}(3)$ entangled states, an involutory flip operator, and a generalized $X$-state density matrix, which decompose the bipartite qutrit Hilbert space into four mutually orthogonal entanglement sectors: the $(2,4)$, $(3,7)$, $(6,8)$, and $(1,5,9)$ subspaces. The concurrence contributions from the first three two-dimensional sectors are evaluated using the Wootters prescription, while the remaining three-dimensional sector is obtained via the usual $I$-concurrence formalism. The quadrature of these sector-resolved contributions, which we refer to as the SU(3) concurrence, provides an analytically tractable framework for calculating the concurrence of two-qutrit pure and mixed system. As an application, using our sector-resolved formulation, we have explored the $\mathrm{SU}(3)$ concurrence of pure SU(3) entangled states, generalized Yu--Eberly mixed state and SU(3) Werner states and compared the results with the conventional $I$-concurrence commonly used to address the entanglement in high dimension.

The analytical tractability of the proposed $SU(3)$
concurrence formalism opens up several avenues for
further investigation. In particular, it remains to be established whether
the sector decomposition can simplify the convex-roof
optimization for generalized two-qutrit states or
provide nontrivial bounds on their entanglement of
formation. Other possible extensions include the
construction of $SU(3)$-based entanglement witnesses
and quantum steering criteria, as well as the
investigation of entanglement dynamics in open qutrit
systems in the presence of dissipation and decoherence,
with particular emphasis on entanglement sudden death
and revival---directions that pose several unresolved
challenges in higher-dimensional quantum information
theory. More broadly, the sector-resolved $SU(3)$ concurrence formalism may provide a versatile foundation for exploring the emerging qutrit-based quantum technologies which encludes high-dimensional quantum key distribution, quantum
error correction, and quantum communication protocols
beyond the conventional qubit paradigm.

\vfill 
\pagebreak

\bibliography{references}

@article{Wootters1997,
  author  = {Hill, Scott and Wootters, William K.},
  title   = {Entanglement of a Pair of Quantum Bits},
  journal = {Phys. Rev. Lett.},
  volume  = {78},
  number  = {26},
  pages   = {5022--5025},
  year    = {1997},
  doi     = {10.1103/PhysRevLett.78.5022}
}

@article{Wootters1998,
  author = {W. K. Wootters},
  title = {Entanglement of Formation of an Arbitrary State of Two Qubits},
  journal = {Phys. Rev. Lett.},
  volume = {80},
  pages = {2245},
  year = {1998}
}

@article{Wootters2001,
  author  = {Wootters, William K.},
  title   = {Entanglement of Formation and Concurrence},
  journal = {Quantum Inf. Comput.},
  volume  = {1},
  number  = {1},
  pages   = {27--44},
  year    = {2001}
}

@book{NielsenChuang2000,
  author    = {Nielsen, Michael A. and Chuang, Isaac L.},
  title     = {Quantum Computation and Quantum Information},
  publisher = {Cambridge University Press},
  address   = {Cambridge, UK},
  year      = {2000},
  isbn      = {978-0-521-63503-5}
}

@article{Rafsanjani2012,
  author  = {Rafsanjani, H S. and Huber, M. and Broadbent, C. J. and Eberly, J. H.},
  title   = {Genuinely multipartite concurrence of N-qubit X matrices},
  journal = {Phys. Rev. A},
  volume  = {86},
  number  = {},
  pages   = {062303},
  year    = {2012}
}

@article{Chen2012,
  author  = {Chen, Zhi-Hua and Ma, Zhi-Hao and G{\"u}hne, Otfried and Severini, Simone},
  title   = {Estimating Entanglement Monotones with a Generalization of the Wootters Formula},
  journal = {Phys. Rev. Lett.},
  volume  = {109},
  number  = {20},
  pages   = {200503},
  year    = {2012},
  doi     = {10.1103/PhysRevLett.109.200503}
}

@article{akhtarshenas2005,
  title   = {Concurrence Vectors in Arbitrary Multipartite Quantum Systems},
  author  = {Akhtarshenas, S. J.},
  journal = {J. Phys. A: Math. Theor.},
  volume  = {38},
  pages   = {6777--6784},
  year    = {2005},
  doi     = {10.1088/0305-4470/38/30/011}
}

@article{Mintert2004,
  author  = {Mintert, Florian and Ku{\'s}, Marek and Buchleitner, Andreas},
  title   = {Concurrence of Mixed Bipartite Quantum States in Arbitrary Dimensions},
  journal = {Phys. Rev. Lett.},
  volume  = {92},
  number  = {16},
  pages   = {167902},
  year    = {2004},
  doi     = {10.1103/PhysRevLett.92.167902}
}

@article{Rungta2001,
  author = {Rungta, Pranaw and Bu\v{z}ek, V. and Caves, Carlton M. and Hillery, M. and Milburn, G. J.},
  title = {Universal State Inversion and Concurrence in Arbitrary Dimensions},
  journal = {Phys. Rev. A},
  volume = {64},
  pages = {042315},
  year = {2001}
}

@article{Bennett1993,
  author = {Bennett, Charles H. and Brassard, Gilles and Cr{\'e}peau, Claude and Jozsa, Richard and Peres, Asher and Wootters, William K.},
  title = {Teleporting an Unknown Quantum State via Dual Classical and Einstein--Podolsky--Rosen Channels},
  journal = {Phys. Rev. Lett.},
  volume = {70},
  number = {13},
  pages = {1895--1899},
  year = {1993},
}

@article{Sen2025,
  author  = {Surajit Sen and Tushar Kanti Dey and Anushree Pandey and Sovik Roy},
  title   = {Quantum Teleportation of a Single Qutrit Using Two-Qutrit Entangled States},
  journal = {Int. J. Quantum Inf.},
  year    = {2025},
  volume  = {23},
  number  = {04},
  pages   = {2540002},
  doi     = {10.1142/S0219749925400027}
}

@article{Yoo1985,
  author    = {H.-I. Yoo and J. H. Eberly},
  title     = {Dynamical theory of an atom with two or three levels interacting with quantized cavity fields},
  journal   = {Phys. Rep.},
  volume    = {118},
  number    = {5},
  pages     = {239--337},
  year      = {1985},
  doi       = {10.1016/0370-1573(85)90015-8}
}

@article{Nath2008,
  author  = {Nath, Mihir Ranjan and Sen, Surajit and Sen, Asoke Kumar and Gangopadhyay, Gautam},
  title   = {Dynamical symmetry breaking of lambda-and vee-type three-level systems on quantization of the field modes},
  journal = {Pramana -- J. Phys.s},
  year    = {2008},
  volume  = {71},
  number  = {1},
  pages   = {77--97},
  doi     = {10.1007/s12043-008-0143-6}
}

@article{Sen2012,
  title   = {Bloch space structure, the qutrit wavefunction and atom–field entanglement in three-level systems},
  author  = {Sen, Surajit and Nath, Mihir Ranjan and Dey, Tushar Kanti and Gangopadhyay, Gautam},
  journal = {Ann. Phys.},
  volume  = {327},
  number  = {2},
  pages   = {224--252},
  year    = {2012},
  doi     = {10.1016/j.aop.2011.11.002},
  publisher = {Elsevier}
}

@article{Senbloch2025,
  author  = {Sen, Surajit and Dey, Tushar Kanti},
  title   = {Phase Portrait of the Qutrit System},
  journal = {Phys. Scr.},
  volume  = {100},
  number  = {9},
  pages   = {095104},
  year    = {2025},
  publisher = {IOP Publishing},
  doi     = {10.1088/1402-4896/adfd21},
}

@article{Albeverio2001,
  author = {S. Albeverio and S. M. Fei},
  title = {A Note on Invariants and Entanglements},
  journal = {J. Opt. B},
  volume = {3},
  pages = {223},
  year = {2001}
}

@book{Bengtsson2006,
  author = {Ingemar Bengtsson and Karol Zyczkowski},
  title = {Geometry of Quantum States},
  publisher = {Cambridge University Press},
  year = {2006}
}

@article{Sen2024,
  author  = {Surajit Sen and Tushar Kanti Dey},
  title   = {An inequality for entangled qutrits in {SU(3)} basis},
  journal = {Quantum Inf. Process.},
  volume  = {23},
  pages   = {267},
  year    = {2024},
  doi     = {10.1007/s11128-024-04477-9}
}

@article{Bertlmann2008,
  author = {R. A. Bertlmann and P. Krammer},
  title = {Bloch Vectors for Qudits},
  journal = {J. Phys. A},
  volume = {41},
  pages = {235303},
  year = {2008}
}

@article{Li2008,
  author  = {Li, You-Quan and Zhu, Guo-Qiang},
  title   = {Concurrence Vectors for Entanglement of High-Dimensional Systems},
  journal = {Front. Phys. China},
  volume  = {3},
  number  = {3},
  pages   = {250--257},
  year    = {2008},
  doi     = {10.1007/s11467-008-0022-2}
}

@article{Kimura2003,
  author = {G. Kimura},
  title = {The Bloch Vector for N-Level Systems},
  journal = {Phys. Lett. A},
  volume = {314},
  pages = {339},
  year = {2003}
}

@article{Yonac2006,
  author  = {Y{\i}n{\i}k, M. and Yu, Ting and Eberly, J. H.},
  title   = {Sudden death of entanglement of two Jaynes-Cummings atoms},
  journal = {J. Phys. B: Atomic, Molecular and Optical Physics},
  volume  = {39},
  pages   = {S621--S625},
  year    = {2006},
  doi     = {10.1088/0953-4075/39/5/S18}
}

@article{YuEberly2007,
  author  = {Yu, Ting and Eberly, J. H.},
  title   = {Evolution from entanglement to decoherence of bipartite mixed "X" states},
  journal = {Quantum Inf. Comput.},
  volume  = {7},
  pages   = {459--468},
  year    = {2007}
}

@article{YuEberly2009,
  author  = {Yu, Ting and Eberly, J. H.},
  title   = {Sudden Death of Entanglement},
  journal = {Science},
  volume  = {323},
  pages   = {598},
  year    = {2009}
}

@article{Rau2009,
  author  = {Rau, A. R. P.},
  title   = {Algebraic characterization of X-states in quantum information},
  journal = {J. Phys. A: Math. Theor.},
  volume  = {42},
  pages   = {412002},
  year    = {2009},
  doi     = {10.1088/1751-8113/42/41/412002}
}

@article{Ali2010,
  title   = {Quantum discord for two-qubit X-states},
  author  = {Ali, Mazhar and Rau, A. R. P. and Alber, Gernot},
  journal = {Phys. Rev. A},
  volume  = {81},
  number  = {4},
  pages   = {042105},
  year    = {2010},
  doi     = {10.1103/PhysRevA.81.042105}
}

@article{Bechmann2000,
  author    = {Bechmann-Pasquinucci, Helle and Peres, Asher},
  title     = {Quantum Cryptography with 3-State Systems},
  journal   = {Phys. Rev. Lett.},
  volume    = {85},
  number    = {15},
  pages     = {3313--3316},
  year      = {2000},
  doi       = {10.1103/PhysRevLett.85.3313}
}

@article{Cerf2002,
  author    = {Cerf, Nicolas J. and Bourennane, Mohamed
               and Karlsson, Anders and Gisin, Nicolas},
  title     = {Security of Quantum Key Distribution
               Using $d$-Level Systems},
  journal   = {Phys. Rev. Lett.},
  volume    = {88},
  number    = {12},
  pages     = {127902},
  year      = {2002},
  doi       = {10.1103/PhysRevLett.88.127902}
}

@article{Collins2002,
  author    = {Collins, Daniel and Gisin, Nicolas and
               Linden, Noah and Massar, Serge and Popescu, Sandu},
  title     = {Bell Inequalities for Arbitrarily
               High-Dimensional Systems},
  journal   = {Phys. Rev. Lett.},
  volume    = {88},
  number    = {4},
  pages     = {040404},
  year      = {2002},
  doi       = {10.1103/PhysRevLett.88.040404}
}

@article{Horodecki2009,
  author    = {Horodecki, Ryszard and Horodecki, Pawe{\l}
               and Horodecki, Micha{\l} and Horodecki, Karol},
  title     = {Quantum entanglement},
  journal   = {Rev. Mod. Phys.},
  volume    = {81},
  number    = {2},
  pages     = {865--942},
  year      = {2009},
  doi       = {10.1103/RevModPhys.81.865}
}

@article{Guhne2009,
  author    = {G{\"u}hne, Otfried and T{\'o}th, G{\'e}za},
  title     = {Entanglement detection},
  journal   = {Phys. Rep.},
  volume    = {474},
  number    = {1--6},
  pages     = {1--75},
  year      = {2009},
  doi       = {10.1016/j.physrep.2009.02.004},
  eprint    = {0811.2803},
  archivePrefix = {arXiv}
}

@article{Erhard2020,
  author    = {Erhard, Manuel and Krenn, Mario and Zeilinger, Anton},
  title     = {Advances in high-dimensional quantum entanglement},
  journal   = {Nat. Rev. Phys.},
  volume    = {2},
  number    = {7},
  pages     = {365--381},
  year      = {2020},
  doi       = {10.1038/s42254-020-0193-5}
}

@article{Friis2019,
  author    = {Friis, Nicolai and Vitagliano, Giuseppe
               and Malik, Mehul and Huber, Marcus},
  title     = {Entanglement certification from theory to experiment},
  journal   = {Nat. Rev. Phys.},
  volume    = {1},
  number    = {1},
  pages     = {72--87},
  year      = {2019},
  doi       = {10.1038/s42254-018-0003-5}
}

@article{Rungta2003,
  author    = {Rungta, Pranaw and Caves, Carlton M.},
  title     = {Concurrence-based entanglement measures for isotropic states},
  journal   = {Physical Review A},
  volume    = {67},
  number    = {1},
  pages     = {012307},
  year      = {2003},
  publisher = {American Physical Society},
  doi       = {10.1103/PhysRevA.67.012307}
}

@article{Fan2003,
  author  = {Heng Fan and Keiji Matsumoto},
  title   = {Concurrence hierarchy for multipartite quantum states},
  journal = {Phys. Rev. A},
  volume  = {67},
  pages   = {022317},
  year    = {2003}
}

\end{document}